\documentclass[aps,prb,a4paper,twocolumn,10pt,floatfix,showpacs,showkeys,amsmath,amssymb,nobibnotes,unsortedaddress,superscriptaddress]{revtex4-2}

\usepackage{graphicx}
\usepackage[export]{adjustbox}
\usepackage[dvipsnames]{xcolor}
\usepackage[utf8]{inputenc}
\usepackage[T1]{fontenc}
\usepackage{amsmath}
\usepackage{xr}
\usepackage{hyperref}
\usepackage{upgreek}
\usepackage{xcolor}
\usepackage{physics}
\usepackage{verbatim}
\usepackage{csquotes}
\usepackage[explicit]{titlesec}
\usepackage{lipsum}
\usepackage{xspace}
\usepackage{appendix}
\usepackage{booktabs}
\usepackage{multirow}
\usepackage{diagbox}
\usepackage{tabularx}
\usepackage{array}
\usepackage{siunitx}

\makeatletter
\renewcommand{\p@subsection}{}
\renewcommand{\p@subsubsection}{}
\makeatother

\graphicspath{{figures/}}

\renewcommand{\thesection}{\arabic{section}}

\titleformat{\section}{\large\bfseries\filcenter}{\thesection.}{1em}{#1}

\setcitestyle{super}
\newcommand{\intextcite}[1]{\hspace{-1 ex} \nocite{#1}\citenum{#1}}

\newcommand{\Jgen}{J_\mathrm{gen}}
\newcommand{\Jrec}{J_\mathrm{rec}}
\newcommand{\Jph}{J_\mathrm{photo}}
\newcommand{\Jsc}{J_\mathrm{sc}}

\newcommand{\Jmpp}{J_\mathrm{mpp}}
\newcommand{\JL}{J_\mathrm{L}}
\newcommand{\JD}{J_\mathrm{D}}

\newcommand{\Jx}{J_\times}
\newcommand{\jx}{j_\times}
\newcommand{\jzero}{j_0}
\newcommand{\vzero}{v_0}
\newcommand{\Jsat}{J_\mathrm{sat}}

\newcommand{\Voc}{V_\mathrm{oc}}
\newcommand{\Vimp}{V_\mathrm{imp}}
\newcommand{\Vext}{V_\mathrm{ext}}
\newcommand{\Vmpp}{V_\mathrm{mpp}}

\newcommand{\Vbi}{V_\mathrm{bi}}

\newcommand{\kT}{k_B T}
\newcommand{\Veff}{V_\mathrm{eff}}
\newcommand{\Vzero}{V_0}

\newcommand{\Rext}{R_\mathrm{ext}}

\newcommand{\nid}{n_\mathrm{id}}
\newcommand{\nsig}{n_\mathrm{\sigma}}

\newcommand{\nstar}{n^{*}}
\providecommand{\alphac}{\alpha_c}

\newcommand{\sigmaoc}{\sigma_\mathrm{oc}}

\newcommand{\etadiss}{\eta_\mathrm{diss}}
\newcommand{\etadissap}{\eta_{\mathrm{diss}}^{\mathrm{app}}}
\newcommand{\etacol}{\eta_\mathrm{col}}
\newcommand{\etacolap}{\eta_{\mathrm{col}}^{\mathrm{app}}}

\newcommand{\bl}{\left(}
\newcommand{\bL}{\left[}
\newcommand{\br}{\right)}
\newcommand{\bR}{\right]}

\newcommand{\der}{\mathrm{d}\,}

\begin{document}

\title{The compensation voltage of organic solar cells is a measure of transport resistance, not charge photogeneration}

\author{Carsten Deibel}
\email[Corresponding author. Email: ]{deibel@physik.tu-chemnitz.de}
\affiliation{Institut für Physik, Technische Universität Chemnitz, 09126 Chemnitz, Germany}

\author{Maria Saladina}
\affiliation{Institut für Physik, Technische Universität Chemnitz, 09126 Chemnitz, Germany}

\begin{abstract}

The photocurrent of organic solar cells is usually determined as the difference between dark and illuminated current. When plotted against an effective voltage $\Veff = \Vzero - V$, it is widely used to extract an exciton dissociation probability $\etadiss$ and a charge collection probability $\etacol$. The compensation voltage $\Vzero$, at which the dark and illuminated current--voltage curves cross, was introduced for single-layer polymer diodes as the bias that compensates the built-in field. However, for the ideal diode equation -- and for any solar cell with voltage-independent generation and perfect charge extraction -- the superposition principle holds: the two curves never cross, and the compensation voltage is infinite. A finite $\Vzero$ is therefore by itself a sign of a non-ideal device. Here, we show analytically that in a bulk-heterojunction solar cell $\Vzero$ is not a flat-band voltage, but is set by the transport resistance. We find that $\Vzero - \Voc$ in units of $\kT/e$ is a function of only the figure of merit $\alpha$ and the recombination and transport ideality factors $\nid$ and $\nsig$, respectively, and approaches zero for large $\alpha$. Our analytical model is validated with temperature- and light intensity-dependent current--voltage data of PM6:Y6, a blend with virtually barrierless charge photogeneration, between 100 and 300\,K and between 0.1 and 1.4\,suns. Our results demonstrate that $\Jph$ against $\Veff$ reports on the transport resistance, not on charge photogeneration.

\end{abstract}


\maketitle

\section{Introduction}

Organic solar cells have recently surpassed power conversion efficiencies of 20\,\%.\cite{yao2026directed} However, papers reporting such impressive devices often contain physical descriptions that have not kept pace with our progress in understanding the fundamental processes in solar cells. Among them is the analysis of the photocurrent against the effective voltage, which is still routinely used to quantify charge generation and collection.\cite{li2026recycling, li2025organic, alam2026impact}

Understanding the losses of organic solar cells requires to distinguish charge generation from charge collection. A recurring aim is to achieve this separation on the basis of a single steady-state current--voltage ($J(V)$) measurement. A popular route was introduced by Mihailetchi \emph{et al.}\ in 2004.\cite{mihailetchi2004photocurrent} The photocurrent, taken as the difference between dark and illuminated current, $\Jph(V) = \JD(V) - \JL(V)$, is plotted against the effective voltage $\Veff = \Vzero - V$. Here, $\Vzero$ is the compensation voltage, defined by $\Jph(\Vzero) = 0$. From this plot, the ratios $\etadiss = \Jph(V{=}0)/\Jsat$ and $\etacol = \Jph(\Vmpp)/\Jsat$ are read as exciton dissociation and charge collection probabilities, where $\Jsat$ is the saturation value of the photocurrent in reverse bias and $\Vmpp$ the voltage at the maximum power point (MPP). The use of this plot is very common: Recently, Armin \emph{et al.}\ surveyed the literature and found that the $\Veff$ plot was used in at least 249 papers since January 2020.\cite{armin2026what} 

We argue that $\Jph$ against $\Veff$ makes no sense as a probe of charge generation.\cite{deibel2025samsec,deibel2026return} First, the $\Veff$ plot does not give a photogeneration yield that represents the fraction of absorbed photons converted into free charges, but rather a voltage-dependent collection efficiency, a charge transport property. Second, $\Vzero$ is not the built-in voltage $\Vbi$: the superposition principle used in the ideal diode equation fails in real devices under illumination, so that the dark and illuminated curves do not cross at $\Vbi$ but rather at a point reflecting imperfect charge extraction, defined by transport resistance losses.

In this paper, we recall that the concept of $\Vzero$ stems from single-layer polymer diodes, where it marked the compensation of the built-in field. This has \emph{not} been confirmed for bulk heterojunction solar cells. First, we apply the conventional analysis to PM6:Y6 and find that the extracted $\etadiss$ and $\etacol$ change with light intensity, which for the former is unphysical because photogeneration is a first order process. Then, we show that in the transport resistance model with voltage-independent generation, $\Vzero$ is finite only because of the transport resistance: $\Vzero - \Voc$ in units of $\kT/e$ depends mainly on the figure-of-merit $\alpha$ that in turn reciprocally depends on the active layer conductivity, with $\Vzero \to \infty$ for $\alpha \to 0$ and $\Vzero \to \Voc$ for large $\alpha$. Finally, we verify this relation with $J(V)$ data of PM6:Y6 between 100 and 300\,K and between 0.1 and 1.4\,suns. Our results establish that the plot of $\Jph$ against $\Veff$ reports on the transport resistance, not on charge photogeneration.

\section{Where \texorpdfstring{$\Veff$}{Veff} and \texorpdfstring{$\Vzero$}{V0} come from}

\subsection{The compensation voltage \texorpdfstring{$\Vzero$}{V0}}
\label{sec:V0history}

The crossing of dark and illuminated current--voltage curves was first exploited in single-layer polymer diodes. Wei \emph{et al.}\ observed in ITO/PPV-derivative/metal diodes that the illuminated curves cross the dark curve at a forward bias $\Vzero$ that scales with the work-function difference of the electrodes.\cite{wei1994photoresponse} They considered the polymer layer to be nearly free of charge carriers, with flat bands and a homogeneous field. In this picture, the applied bias cancels the built-in field at $\Vzero = \Vbi$, and the photocurrent vanishes. $\Vzero$ was reported to be independent of light intensity, temperature and thickness, and the same crossing was later used as a ``saturated photovoltage'' to measure $\Vbi$.\cite{wei1997photoresponse} Malliaras \emph{et al.}\ introduced the name compensation voltage and showed by comparison to electroabsorption measurements that $\Vzero = \Vbi$ only at low temperature for several cathode materials, whereas at room temperature $\Vzero$ lies below $\Vbi$ by a few tenths of a volt.\cite{malliaras1998photovoltaic} All of these studies have in common that they consider only single-layer diode with interfacial or weak bulk generation and a negligible carrier density below $\Vbi$.

It is instructive to consider what $\Vzero$ would be if the superposition principle held. For the ideal diode equation with voltage-independent generation and loss-free extraction, the illuminated curve is the dark curve shifted by the generation current at every voltage. The curves never cross, and $\Vzero \to \infty$. A finite $\Vzero$ therefore always means that superposition is broken, and the question is by what. In a bulk-heterojunction solar cell, $\Vzero$ is not the flat-band voltage: as we show in Section~\ref{sec:theory}, it is set by the transport resistance. Nevertheless, the identification of $\Vzero$ with $\Vbi$ survived. For instance, in Ref.~\intextcite{kyaw2013improved} the abscissa is an ``internal voltage'' $\Vbi - V$, with $\Vbi$ called the built-in voltage and defined as the voltage of zero photocurrent, without independent experimental verification.

\subsection{The \texorpdfstring{$\Jph$}{Jphoto} vs.\ \texorpdfstring{$\Veff$}{Veff} analysis of Mihailetchi \emph{et al.}}
\label{sec:blom}

Mihailetchi \emph{et al.}\ applied the construction to MDMO-PPV:PCBM solar cells and approximated the internal field as $(\Vzero - V)/L$, with $L$ the active layer thickness.\cite{mihailetchi2004photocurrent} At high $\Veff$, they described the photocurrent by a field- and temperature-dependent generation rate $G(T,F) = G_\mathrm{max}\,\etadiss(T,F)$. For $\etadiss$ they used Braun's model of charge-transfer state dissociation\cite{braun1984electric} -- Onsager theory with a finite lifetime of the bound pair -- averaged over a distribution of electron--hole distances. As a side note, the review by Liraz and Tessler explains why using the Braun--Onsager model is not recommended.\cite{liraz2022charge} Mihailetchi \emph{et al.}\ concluded that only 60\,\% of the bound pairs dissociate at short circuit, and read $\Jph/\Jsat$ at $V=0$ and at the MPP as dissociation efficiency.

In MDMO-PPV:PCBM, geminate recombination did limit the photocurrent, and the analysis of Ref.~\intextcite{mihailetchi2004photocurrent} at least accounts for the occurring physical processes. The problem is the later short form and its transfer to systems with field-independent generation,\cite{perdigontoro2020barrierless} i.e.\ state-of-the-art solar cells based on non-fullerene acceptors, including PM6:Y6. A potential problem is that $\etacol$ is often found to be close to unity, so that remaining losses are blamed on incomplete dissociation. We emphasise that all of this presumes that $\Jph$ is indeed the photocurrent, which it is not.

\subsection{The short form: \texorpdfstring{$\etadiss$}{etadiss} and \texorpdfstring{$\etacol$}{etacol}}
\label{sec:PdissPcoll}

We now turn to the short form of the analysis. The definitions commonly used today are\cite{li2026recycling, li2025organic}
\begin{equation}\label{eq:Pdef}
\begin{gathered}
    \etadiss = \frac{\Jph(V = 0)}{\Jsat} , \\
    \etacol = \frac{\Jph(V = \Vmpp)}{\Jsat} , \\
    \Jsat = \Jph(V_\mathrm{rev}) .
\end{gathered}
\end{equation}
Here, $V_\mathrm{rev}$ is a reverse bias at which $\Jph$ is taken as saturated, i.e.\ at which all excitons are assumed to be dissociated and all charges collected -- this is in analogy to the original approach.\cite{mihailetchi2004photocurrent} An often used variant replaces the photocurrent by the illuminated current at short circuit and at the MPP, $\etadiss = \Jsc/\Jsat$ and $\etacol = \Jmpp/\Jsat$.\cite{alam2026impact} Neither variant refers to an independently measured photogeneration current.

We point out that these definitions are simple and commonly used, but they are not physically meaningful. A photocurrent, taken as the difference of dark and illuminated current, is well defined only for the ideal diode equation. There, both curves carry the same recombination current at a given voltage, and their difference equals the generation current at all voltages. With a transport resistance, the two currents are subtracted at the same external voltage $\Vext$, but they belong to different implied voltages $\Vimp$, and thus to different recombination currents. Since $\Jph$ is generally not a photocurrent, we suggest to call it the \emph{not-photocurrent},
\begin{equation}\label{eq:notphoto_def}
    \Jph(V) \equiv \JD(V) - \JL(V) .
\end{equation}
What the not-photocurrent contains is derived in Section~\ref{sec:notphoto}.

\section{Conventional analysis of PM6:Y6}
\label{sec:conventional}

\begin{figure*}[tb]
    \centering
    \includegraphics[width=0.85\linewidth]{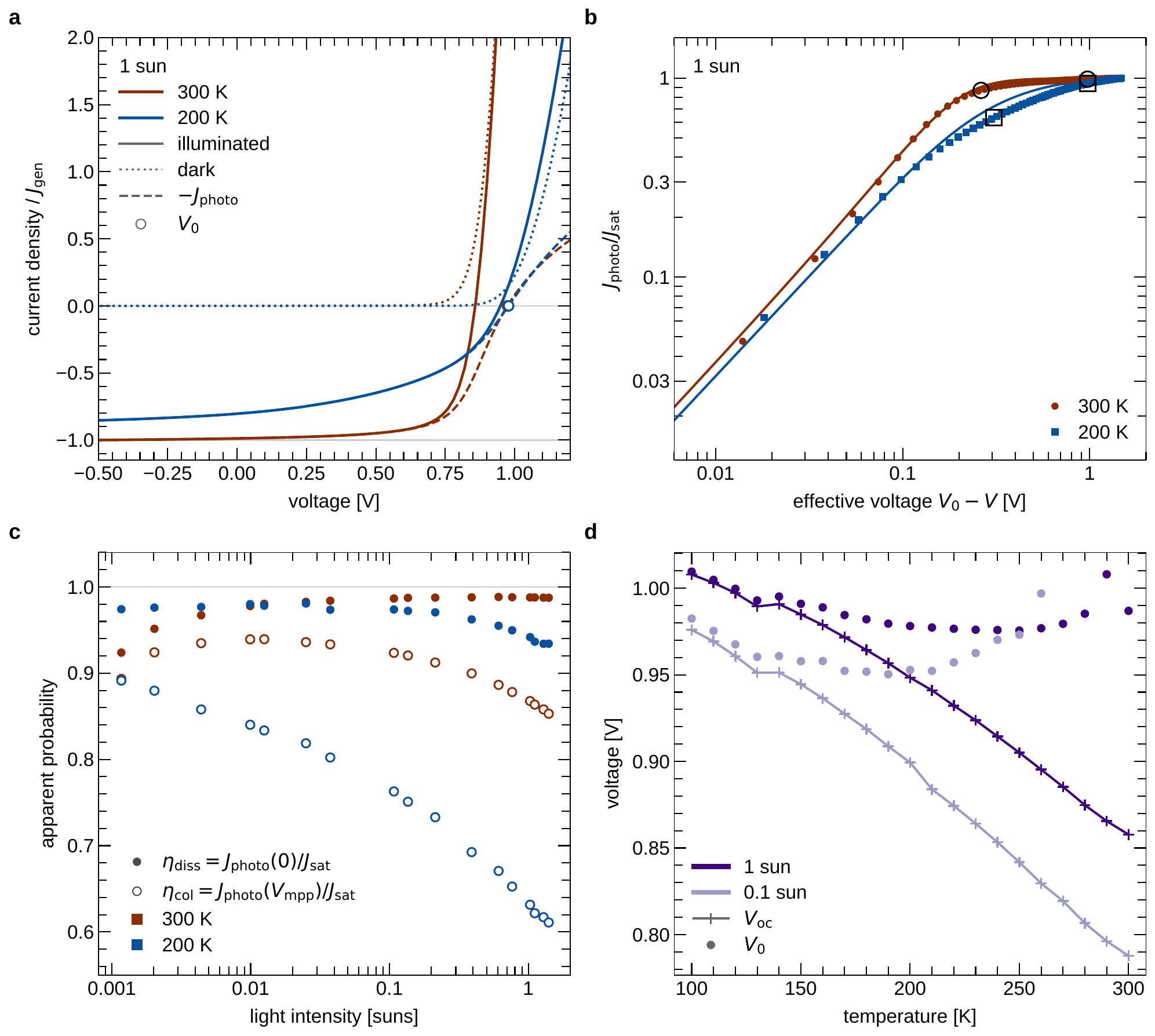}
    \caption{Conventional photocurrent analysis applied to a PM6:Y6 solar cell, and its reference voltage. (a) Illuminated current $\JL$ (solid), dark current $\JD$ (dotted) and their difference, shown as $-\Jph = \JL - \JD$ (dashed), at 300\,K and 200\,K for 1\,sun, divided by the generation current $\Jgen$. Circles mark $\Vzero$. (b) $\Jph$ at 1\,sun, normalised to its value $\Jsat$ at $-0.5$\,V, against $\Veff = \Vzero - V$ for 300\,K and 200\,K. Symbols: data. Lines: transport resistance model with voltage-independent generation, see Section~\ref{sec:theory}. Rings mark short circuit and the maximum power point. (c) Apparent probabilities $\etadiss$ (filled symbols) and $\etacol$ (open symbols) from Eq.~\eqref{eq:Pdef} against light intensity for both temperatures. (d) $\Vzero$ (circles) and $\Voc$ (crosses, connected by lines) against temperature for 1\,sun and 0.1\,sun. Where no circle is shown (0.1\,sun, 270--300\,K), $\Vzero$ lies above the measured voltage range, i.e.\ the dark and illuminated curves do not cross within the sweep.}
    \label{fig:readout}
\end{figure*}

As test case, we chose the well-studied PM6:Y6 solar cell. In this blend, free charge generation is barrierless: time-delayed collection field (TDCF) experiments demonstrated that charge generation is insensitive to the applied field, and the activation energy of the short-circuit external quantum efficiency is only 6\,meV, with efficient generation down to $\approx 125$\,K.\cite{perdigontoro2020barrierless} A geminate, field-dependent loss is therefore not expected, also not at 200\,K. Independently, a generation yield of 0.984 was determined for PM6:Y6 by TDCF.\cite{armin2026what} We measured $J(V)$ curves in the dark and under illumination between 100 and 300\,K in steps of 10\,K, at 17 light intensities from $10^{-3}$ to 1\,sun.

Figure~\ref{fig:readout}a shows the dark and illuminated current as well as the not-photocurrent at 1\,sun, normalised to $\Jgen$. The not-photocurrent changes sign at $\Vzero$. We now apply the conventional analysis to the data, the results are shown in Figure~\ref{fig:readout}b,c and summarised in Table~\ref{tab:1}. At 300\,K, $\etadiss = 0.99$ without intensity dependence between 0.01 and 1\,sun, whereas $\etacol$ decreases from 0.92 at 0.1\,sun to 0.87 at 1\,sun. At 200\,K, $\etadiss$ decreases from 0.97 at 0.1\,sun to 0.94 at 1\,sun, and $\etacol$ from 0.76 to 0.63. If field-dependent photogeneration was responsible for these values, they would be independent of light intensity, as a geminate loss does not depend on it. The intensity dependence shows that $\etadiss$ and $\etacol$ do not measure photogeneration in this device. This raises the question of what determines the reference voltage $\Vzero$. As preview, the lines in Figure~\ref{fig:readout}b were calculated with the transport resistance model of Section~\ref{sec:theory} for a generation yield of one; we return to them in Section~\ref{sec:experiment}. 

Figure~\ref{fig:readout}d shows $\Vzero$ and $\Voc$ against temperature for 1\,sun and 0.1\,sun. $\Voc$ decreases almost linearly with increasing temperature. $\Vzero$ behaves differently. It depends only weakly on temperature and lies between 0.95 and 1.01\,V. (At 0.1\,sun and 270\,K and above, the dark and illuminated curves do not cross within the measured voltage range.) Consequently, the distance $\Vzero - \Voc$ at 1\,sun shrinks from $\approx 130$\,mV at 300\,K to 30\,mV at 200\,K and roughly zero at 100\,K. At 150\,K and below, $\Vzero$ approaches $\Voc$ to less than $kT/e$ and follows its temperature and intensity dependence. A flat-band voltage would do neither. In the following, we show that the transport resistance accounts for these observations.

\begin{table}[tb]
    \caption{Conventional short form read-out for PM6:Y6. $\etadiss$, $\etacol$: Eq.~\eqref{eq:Pdef} with $\Jsat = \Jph(-0.5\,\mathrm{V})$. $\alpha$: figure of merit of the transport resistance, Eq.~\eqref{eq:sigma}. The curves closest to 1 and 0.1\,sun are listed (1.03 and 0.11\,suns).}
    \label{tab:1}
    \centering
    \begin{tabular}{ccccc}
        \toprule
        $T$ (K) & suns & $\alpha$ & $\etadiss$ & $\etacol$ \\
        \midrule
        300 & 1   & 1.14 & 0.988 & 0.868 \\
        300 & 0.1 & 0.36 & 0.987 & 0.924 \\
        200 & 1   & 11.1 & 0.942 & 0.632 \\
        200 & 0.1 & 3.77 & 0.974 & 0.763 \\
        \bottomrule
    \end{tabular}
\end{table}

\section{Theory: \texorpdfstring{$\Vzero$}{V0} from the transport resistance}
\label{sec:theory}

In this section, we present a theory that explains the origin of the compensation voltage $\Vzero$ by the transport resistance. First, we outline what the not-photocurrent contains and under which condition the dark and illuminated curves cross. Then, we show that field-dependent photogeneration alone does not lead to a crossing. Finally, we derive $\Vzero$ within the transport resistance model and find that its distance from $\Voc$ is determined by the figure of merit $\alpha$ and the ideality factors $\nid$ and $\nsig$.

\subsection{What the not-photocurrent contains}
\label{sec:notphoto}

We first outline what the not-photocurrent, Eq.~\eqref{eq:notphoto_def}, contains, before specifying a model; for the derivation, please refer to Sections~S1.3 and S1.4 in the Supplemental Material. The illuminated and dark currents are $\JL = J_\mathrm{rec,L} - \Jgen$ and $\JD = J_\mathrm{rec,D} - J_0$, respectively. With $\Jgen - J_0 = eLG$,
\begin{equation}\label{eq:notphoto}
\begin{gathered}
    \Jph = eLG - \Delta\Jrec , \\
    \Delta\Jrec = J_\mathrm{rec,L}(\Vext) - J_\mathrm{rec,D}(\Vext) .
\end{gathered}
\end{equation}
The difference $\Delta\Jrec$ vanishes only if $\Vimp$ is the same in the dark and under illumination, i.e.\ without transport resistance. Then, the superposition principle holds, $\Jph = eLG$ at all voltages, and the curves never cross: $\Vzero \to \infty$. A crossing, $\Jph(\Vzero) = 0$, requires $\Delta\Jrec = eLG$. With complete extraction at $V_\mathrm{rev}$, $\Jsat = eLG = \Jgen(1 - \jzero)$ with $\jzero = J_0/\Jgen$, and
\begin{equation}\label{eq:etaapp}
\begin{gathered}
    \frac{\Jph(V)}{\Jsat} = 1 - \frac{\Delta\Jrec(V)}{eLG} , \\
    \etadissap = \frac{\Jph(0)}{\Jsat} = -\frac{\JL(0)}{eLG} , \\
    \etacolap = \frac{\Jph(\Vmpp)}{\Jsat} = \frac{\JD(\Vmpp) - \JL(\Vmpp)}{eLG} .
\end{gathered}
\end{equation}
Equation~\eqref{eq:etaapp} shows what the two numbers mean. The apparent $\etadissap$ is the net short-circuit extraction efficiency of the illuminated cell, since $\JD(0) = 0$. The apparent $\etacolap$ is the net extraction efficiency at the MPP, $-\JL(\Vmpp)/eLG$, plus the dark current at that voltage. Both are unity without transport resistance and both decrease with increasing transport resistance, even if the generation yield is one throughout. In short, both numbers are the same normalised not-photocurrent, read at two voltages. There is no separate physical definition behind ``dissociation'' and ``collection'', in particular not for systems with barrierless charge photogeneration.

\subsection{What a compensation voltage would mean for field-dependent photogeneration}
\label{sec:fieldgen}

Before we turn to the transport resistance, we consider whether a field-dependent generation could be the origin of the compensation voltage. Without transport resistance, $\Vext = \Vimp$ and $\Delta\Jrec = 0$, so that Eq.~\eqref{eq:notphoto} becomes
\begin{equation}\label{eq:fieldgen}
    \JD(V) - \JL(V) = e L G_\mathrm{CT}\, \etadiss\bl F(V) \br .
\end{equation}
Here, $G_\mathrm{CT}$ stands for the generation rate of charge-transfer states. A crossing of the two JV curves then requires $\etadiss(F(\Vzero)) = 0$. With $F = (\Vbi - V)/L$ and Braun's $\etadiss = k_d(F)/[k_d(F) + k_f]$, the dissociation rate at zero field is finite, so that the curves approach each other but do not cross. Hence, if $\Vzero$ had anything to do with photogeneration, $\Jph$ against $\Veff$ would not reach zero at flat band. Consequently, a finite $\Vzero$ requires that superposition is broken by something other than field-dependent photogeneration.

\subsection{The compensation voltage in the transport resistance model}
\label{sec:theoryV0}

We describe the solar cell by the transport resistance model.\cite{neher2016new, wurfel2015impact, saladina2025transport} Recombination is governed by the implied voltage $\Vimp$, and the voltage loss due to transport resistance is the difference between the external voltage $\Vext$ and $\Vimp$,
\begin{equation}\label{eq:diode}
\begin{gathered}
    J = J_0 \exp\bl \frac{e\Vimp}{\nid\kT} \br - \Jgen , \\
    \Vext = \Vimp + \frac{J L}{\sigma(\Vimp)} ,
\end{gathered}
\end{equation}
\begin{equation}\label{eq:sigma}
\begin{gathered}
    \sigma = \sigmaoc \exp\bl \frac{e(\Vimp - \Voc)}{\nsig\kT} \br , \\
    \alpha = \frac{e L}{\kT} \cdot \frac{\Jgen}{\sigmaoc} .
\end{gathered}
\end{equation}
Here, $J_0$ is the dark saturation current density, $\Jgen$ the generation current density, $\nid$ the recombination ideality factor, $\sigma$ the effective conductivity of the active layer, $\sigmaoc$ its value at open circuit, and $\nsig$ the transport ideality factor. The figure of merit $\alpha$ is a measure of the transport resistance at open circuit.\cite{neher2016new} We assume that charge generation is voltage-independent, that $\sigma$ depends on $\Vimp$ only and identically in the dark and under illumination, and that $\Jgen \gg J_0$. The not-photocurrent in this model is given by Eq.~\eqref{eq:notphoto}. At equal external voltage the implied voltages differ, so that subtracting the dark curve does not remove recombination.

At the crossing, the dark and illuminated curves have equal current and equal external voltage. We define the normalised crossing current $\jx = \Jx/\Jgen$, the normalised distance $\vzero = e(\Vzero-\Voc)/\kT$ and $\jzero = J_0/\Jgen = \exp(-e\Voc/\nid\kT)$. For $\jx \gg \jzero$, we find
\begin{equation}
    \alpha \approx 
    \frac{\nid\ln(1+\dfrac{1}{\jx})}
    {\jx^{1-\nid/\nsig}\left[1-\left(\frac{\jx}{1+\jx}\right)^{\nid/\nsig}\right]} ,
\label{eq:alpha_crossing_approx}
\end{equation}
\begin{equation}
    \vzero =
    \nid\ln(1+\jx)
    +\alpha\frac{\jx}{(1+\jx)^{\nid/\nsig}} . 
\label{eq:V0_exact}
\end{equation}
Together, Eqs.~\eqref{eq:alpha_crossing_approx} and \eqref{eq:V0_exact} yield $\vzero(\alpha)$ in parametric form. We emphasise that $\Vzero - \Voc$ in units of $\kT/e$ depends on $\alpha$, $\nid$ and $\nsig$ only.

\begin{figure*}[tb]
    \centering
    \includegraphics[width=0.75\linewidth]{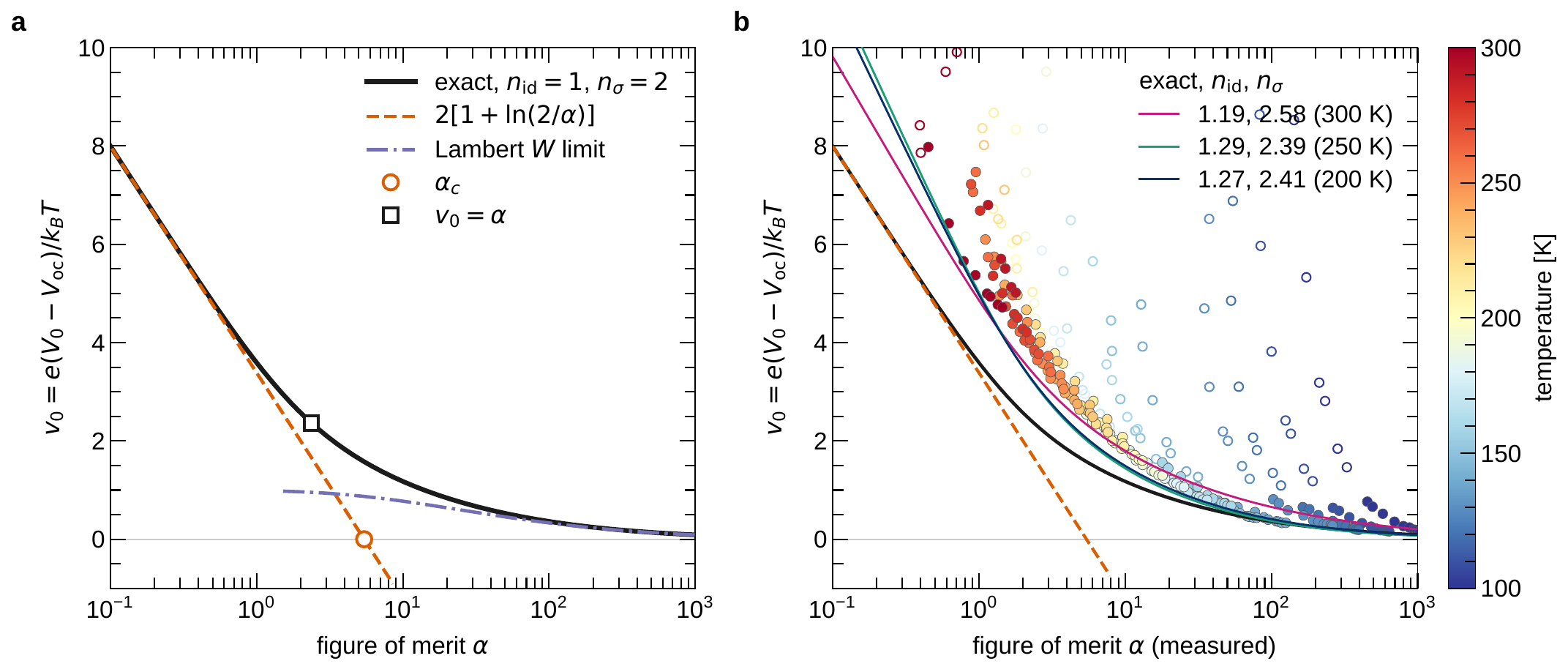}
    \caption{Distance of the compensation voltage from the open-circuit voltage, $\vzero = e(\Vzero - \Voc)/\kT$, against the figure of merit $\alpha$. (a) Theory for $\nid = 1$, $\nsig = 2$. Thick line: exact solution, Eqs.~\eqref{eq:alpha_crossing_approx} and \eqref{eq:V0_exact}, with the weak-loss approximation Eq.~\eqref{eq:V0simple} (dashed) and the strong-loss limit Eq.~(S33) (dash-dotted). Circle: $\alphac$, where the weak-loss approximation reaches $\Vzero = \Voc$. Square: crossover $\jx = 1$, where $\vzero = \alpha$, Eq.~\eqref{eq:crossover}. (b) PM6:Y6, 100--300\,K, measured $\vzero$ against measured $\alpha$. Filled symbols: 0.1--1.4\,suns. Open symbols: below 0.1\,sun, i.e.\ outside the intensity range in which $\nid$ and $\nsig$ were determined, so that they are not expected to follow the lines. Thick and dashed lines as in (a); thin lines: exact solutions for the ideality factors determined at 300\,K, 250\,K and 200\,K.}
    \label{fig:V0alpha}
\end{figure*}

First, we consider weak transport loss ($\jx\gg1$), for which
\begin{equation}\label{eq:V0small}
\begin{gathered}
    \vzero\approx \nstar\ln\!\left(\frac{\nsig}{\alpha}\right)+\nsig = \nstar\ln\frac{\alphac}{\alpha} , \\
    \nstar = \frac{\nid\nsig}{\nsig - \nid} , \\
    \alphac = \nsig \exp\bl \frac{\nsig - \nid}{\nid} \br .
\end{gathered}
\end{equation}
Here, $\alphac$ is the value of $\alpha$ at which this weak-loss form reaches $\Vzero = \Voc$. It is an extrapolation: the exact $\Vzero - \Voc$ is still 1.5--$2.4\,\kT/e$ there (circle in Figure~\ref{fig:V0alpha}a). For the ideal case $\nid = 1$ and $\nsig = 2$,
\begin{equation}\label{eq:V0simple}
\begin{gathered}
    \vzero \simeq 2 \bL \ln\frac{2}{\alpha} + 1 \bR , \\
    \alphac = 2e \approx 5.4 .
\end{gathered}
\end{equation}
Since $\alpha \propto \Jgen^{1-\nid/\nsig}$ (Eq.~\eqref{eq:sigma} with $\sigmaoc \propto \Jgen^{\nid/\nsig}$, having used Eq.~\ref{eq:diode} at $J=0$), the term $\nstar\ln(1/\alpha)$ in Eq.~\eqref{eq:V0small} contributes $\nid\ln(1/\Jgen)$ to $e\Vzero/\kT$, which exactly cancels the intensity dependence of $\Voc$. Therefore, $\Vzero$ is independent of light intensity in this limit. This corresponds to the intensity-independent $\Vzero$ of the early literature (Section~\ref{sec:V0history}) and to the weak intensity dependence of $\Vzero$ at high temperatures in Figure~\ref{fig:readout}d. For $\alpha \to 0$, $\Vzero \to \infty$ and superposition is recovered.

Next, we consider strong transport loss ($\jzero\ll \jx\ll1$). In this limit $\Vzero \to \Voc$, as observed at low temperatures in Figure~\ref{fig:readout}d; a closed form with the Lambert $W$ function is given in the Supplemental Material, Eq.~(S33). The crossover between the two regimes, $\jx=1$, is reached at $\alpha = \alpha_\mathrm{crossover}$,
\begin{equation}\label{eq:crossover}
\begin{gathered}
    \vzero\simeq\alpha,\qquad \Vzero-\Voc\simeq\frac{\alpha\kT}{e}=\frac{L\Jgen}{\sigmaoc} , \\
    \alpha_\mathrm{crossover} \simeq \frac{\nid \ln 2}{1 - 2^{-\nid/\nsig}} .
\end{gathered}
\end{equation}
For the ideal case, $\vzero= \alpha_\mathrm{crossover} \approx 2.37$ (square in Figure~\ref{fig:V0alpha}a). Figure~\ref{fig:V0alpha}a compares the approximations with the exact solution. Equation~\eqref{eq:V0small} -- for $\nid = 1$ and $\nsig = 2$ -- is accurate within $0.1\,\kT/e$ for $\alpha \lesssim 0.7$ and within $0.5\,\kT/e$ for $\alpha \lesssim 1.5$--$2$, and Eq.~(S33) within 10\,\% for $\alpha \gtrsim 100$. In between, Eqs.~\eqref{eq:alpha_crossing_approx} and \eqref{eq:V0_exact} have to be used. 

For the conventional analysis, these findings imply that $\Veff = \Vzero - V$ is a transport-dependent voltage reference, and $\Jph$ a transport-dependent current, Eq.~\eqref{eq:notphoto}. For the detailed derivation for arbitrary ideality factors, including the apparent $\etadiss$ and $\etacol$ of the model, the interested reader is referred to Section~S1 in the Supplemental Material.

\section{Experiment: \texorpdfstring{$\Vzero$}{V0} and \texorpdfstring{$\alpha$}{alpha} in PM6:Y6}
\label{sec:experiment}

To compare the data with the model, we determined $\alpha$ from the slope of the illuminated curve at $\Voc$. $\Jgen$ was determined for each light intensity at 300\,K and used at all temperatures. The ideality factors $\nid$ and $\nsig$ were evaluated between 0.1 and 1\,sun, with one value per temperature (see Experimental Section and Section~S2 in the Supplemental Material) for simplicity, in contrast to a full analysis of their open-circuit voltage dependence.\cite{saladina2023power} We find that $\nid$ increases from 1.19 at 300\,K to 1.64 at 100\,K, while $\nsig$ lies between 2.3 and 2.7 and $\nstar$ between 2.2 and 5.1 (Figures~S1 and S2). At 1\,sun, $\alpha$ rises from 1.1 at 300\,K to 11 at 200\,K and $\approx 10^3$ at 100\,K.

Figure~\ref{fig:V0alpha}b shows the central result: plotted as $\vzero$ against $\alpha$, the data of all temperatures at 0.1\,sun and above (filled symbols) fall onto a narrow band, which is enclosed by the exact solutions for the ideality factors determined at 300, 250 and 200\,K. $e(\Vzero - \Voc)/\kT$ decreases from $\approx 8$ to $\approx 0.2$ as $\alpha$ grows over three orders of magnitude. The data follow the exact solution, Eqs.~\eqref{eq:alpha_crossing_approx} and \eqref{eq:V0_exact}, without a free parameter. The median deviation of the measurement from the model is $+0.5\,\kT/e$. Below 0.1\,sun (open symbols), the measured $\vzero$ lies above the exact solution; these intensities are outside the range in which $\nid$ and $\nsig$ were determined and are not considered in the comparison. The simple approximation Eq.~\eqref{eq:V0simple} with $\nid = 1$ and $\nsig = 2$ is too low by 2--4\,$\kT/e$ for this device, which shows that the general form with the measured ideality factors is needed. We note that $\Vzero$ is not independent of light intensity: it follows $\Voc$ once $\alpha \gtrsim \alphac$, which at 1\,sun is the case at 220\,K and below.

The same model, with a generation yield of one, reproduces the shape of $\Jph(\Veff)$ at 1\,sun for both temperatures (lines in Figure~\ref{fig:readout}b).

\section{Discussion}

Our findings lead to a reinterpretation of the conventional quantities. $\Vzero$ is the voltage at which $eLG = \Delta\Jrec$, not a flat-band voltage, and $\Veff$ is a transport-dependent voltage reference. $\etadiss$ is the net short-circuit extraction efficiency, which is unrelated to photogeneration efficiency, and $\etacol$ is the same quantity at the MPP plus a dark-current contribution.

Armin \emph{et al.}\ reached a similar conclusion on $\etadiss$ from their model, drift--diffusion simulations and ten material systems at room temperature and 1\,sun.\cite{armin2026what} Our work provides an analytical relation $\Vzero(\alpha)$ based on our transport resistance framework,\cite{saladina2025transport}, verified on one device in which $\alpha$ is tuned by temperature and light intensity.

We share their recommendation to normalise to an independently measured generation current instead of $\Jsat$, and add: do not use $\Jph$. The transport resistance is not only the major fill factor loss of state-of-the-art organic solar cells,\cite{wang2025transport} but also the main enabler of a finite $\Vzero$ -- not photogeneration. Instead of the $\Veff$ plot, we suggest to determine $\alpha$ from the slope of the illuminated curve at $\Voc$,\cite{saladina2025transport, neher2016new} the transport resistance from the comparison of suns-$\Voc$ and $J(V)$ curves,\cite{wang2025transport} and the generation yield from TDCF.\cite{perdigontoro2020barrierless, saladina2020chargephotogeneration}

\section{Conclusion}

We investigated the origin of the compensation voltage $\Vzero$ in organic solar cells. We find that $\Vzero$ exists because the transport resistance breaks the superposition principle, not because the built-in field is compensated. Its distance from the open-circuit voltage, $\Vzero - \Voc$, follows from the transport resistance figure-of-merit $\alpha$, and the ideality factors $\nid$ and $\nsig$ for recombination and transport, respectively. We verified our model on PM6:Y6 over three orders of magnitude in $\alpha$, employing temperature- and light intensity-dependent $J(V)$ measurements. Our results establish that $\Jph$ against $\Veff$, $\etadiss$ and $\etacol$ do not measure charge photogeneration. We propose that the use of plots of photocurrent versus effective voltage and determination of dissociation probability just from $J(V)$ curves should be omitted, due to the lack of physical meaning.

\section{Experimental Section}

\noindent\textbf{Devices:}
The PM6:Y6 solar cell is the device studied in Ref.~\intextcite{saladina2023power}, where its fabrication is described. PM6 and Y6 were purchased from 1-Material Inc.\ and used as received. The active layer blend solution (1:1.2 w/w, 10\,mg\,ml$^{-1}$ in chloroform with 0.5\,vol.-\% of 1-chloronaphthalene) was stirred overnight at room temperature. Pre-patterned indium tin oxide (ITO)-coated glass substrates were cleaned in an ultrasonic bath with detergent, acetone, isopropanol and deionised water, and exposed to low-pressure oxygen plasma for 5\,min. A 35\,nm layer of poly(3,4-ethylenedioxythiophene) polystyrene sulfonate (PEDOT:PSS, Clevios AI 4083, Heraeus) was spin-coated and annealed at 140\,$^\circ$C for 10\,min. The active layer was spin-coated from the blend solution at 3000\,r.p.m.\ in a nitrogen-filled glovebox. The solar cell was completed by 5\,nm of bathocuproine (BCP, Ossila BV) and 100\,nm of Ag, thermally evaporated through a shadow mask, yielding an active area of 4.0\,mm$^2$ and the layer sequence glass/\allowbreak ITO/\allowbreak PEDOT:PSS/\allowbreak PM6:Y6/\allowbreak BCP/\allowbreak Ag. 

\noindent\textbf{Measurements:}
The current--voltage characteristics were recorded with the set-up of Ref.~\intextcite{saladina2023power}; the suns-$\Voc$ data reported there were extracted from the $J(V)$ sweeps evaluated here. The sample was excited by a continuous wave laser (Omicron LDM A350) at a wavelength of 515\,nm. The illumination intensity was varied by the laser output power and by Thorlabs neutral density filters in Standa motorised filter wheels, and monitored by a silicon photodiode throughout the measurement. The laser intensity corresponding to 1\,sun was set by matching $\Jsc$ to the value measured with a solar simulator under 1\,sun AM1.5G illumination; at this intensity $\Jgen = 22.3$\,mA\,cm$^{-2}$ at 300\,K. Light intensities are given in suns as $\Jgen$ at 300\,K divided by this value. Three laser output powers (40, 60 and 80\,mW) were used, each covering all intensity steps with the filters; the 60\,mW set is evaluated here. The current was measured with a Keithley 2634b source measure unit. During the experiment the sample was held in a Linkam Scientific LTS420 cryostat, cooled by a constant flow of liquid nitrogen using a Linkam Scientific LNP96-S liquid nitrogen pump and a T96-S temperature controller. $J(V)$ curves were recorded from 100\,K to 300\,K in steps of 10\,K, in the dark ($-1$ to 1.5\,V, 10\,mV steps) and under 17 illumination intensities between $1.2\times10^{-3}$ and 1.4\,suns ($-0.5$ to 1.5\,V, 20\,mV steps). At each temperature the dark sweep was recorded first, followed by the illuminated sweeps. The sweeps show negligible hysteresis. We point out that we did not alternate dark and illuminated measurements per voltage point, \cite{malliaras1998photovoltaic, limpinsel2010photocurrent} so that in our case the uncertainty for determination of the not-photocurrent -- and, from it, $\Vzero$, at current densities ten or more times higher than the generation current density -- is larger particularly at higher temperatures. 

\noindent\textbf{Evaluation:}
Analysis scripts for data evaluation were written in python with help of Claude 5.2 Fable (accessed December 2026). All AI-generated code was reviewed, tested, and revised by C.D., who confirms accuracy and reproducibility of results. The not-photocurrent $\Jph = \JD - \JL$ was calculated at the voltages of the illuminated curve, onto which the dark curve was interpolated; no correction for an external series resistance $\Rext$ was applied. $\Voc$ was determined from $\JL = 0$ and $\Vzero$ from the sign change of $\Jph$, both by linear interpolation between the measured points. At 300\,K, the dark sweep lies 1--2\,\% below the illuminated sweeps above 0.95\,V, also at the lowest light intensity, whereas at all other temperatures it lies above them, by up to 1.4\,\% between 200 and 290\,K. Since $\Vzero$ at 300\,K is reached at currents of several $\Jgen$, an offset of this size shifts $\Vzero$ by 10--20\,mV at 1\,sun and by more at lower intensities. For the evaluation of $\Vzero$ against $\alpha$ (Figures~\ref{fig:readout}d and \ref{fig:V0alpha}b), we therefore used the illuminated sweep at the lowest intensity ($1.2\times10^{-3}$\,suns) as reference instead of the dark sweep for the 300\,K curves at 0.1\,sun and above; its generation current is about 1\,\% or less of that of the evaluated curves. At all other temperatures, and for Figure~\ref{fig:readout} and Table~\ref{tab:1} at both temperatures, the dark sweep was used. The generation current $\Jgen$ of each intensity step was estimated from $\Jph$ at $-0.5$\,V and 300\,K, and used at all temperatures. The figure of merit was calculated as $\alpha = e\Jgen (\der V/\der J)_{\Voc}/\kT - \nid$, with the shunt conductance of the dark curve removed from the slope. The ideality factor $\nid$ was determined from the slope of $\Voc$ against $\ln\Jgen$, and $\nsig$ from $\alpha \propto \Jgen^{1 - \nid/\nsig}$, both between 0.1 and 1\,sun and with one value per temperature. The maximum power point was determined for each illuminated curve.

\section*{Acknowledgements}

We thank the Deutsche Forschungsgemeinschaft (DFG) for funding this work (Research Unit FOR~5387 POPULAR, project no.~461909888).

\section*{Conflicts of Interest}

The authors declare no conflicts of interest.

\section*{Data Availability Statement}

The data that support the findings of this study are available from the corresponding author upon friendly request.

\bibliographystyle{apsrev4-2}
\bibliography{references}

@article{saladina2025transport,
  title={Transport resistance strikes back: unveiling its impact on fill factor losses in organic solar cells},
  author={Saladina, Maria and Deibel, Carsten},
  journal={Reports on Progress in Physics},
  volume={88},
  number={3},
  pages={038001},
  year={2025},
  doi={10.1088/1361-6633/adb20c}
}

@article{wang2025transport,
  title={Transport resistance dominates the fill factor losses in record organic solar cells},
  author={Wang, Chen and MacKenzie, Roderick CI and W{\"u}rfel, Uli and Neher, Dieter and Kirchartz, Thomas and Deibel, Carsten and Saladina, Maria},
  journal={Advanced Energy Materials},
  volume={16},
  number={3},
  pages={2405889},
  year={2025},
  publisher={Wiley Online Library}
}

@article{wurfel2015impact,
  title={Impact of charge transport on current--voltage characteristics and power-conversion efficiency of organic solar cells},
  author={W{\"u}rfel, Uli and Neher, Dieter and Spies, Annika and Albrecht, Steve},
  journal={Nature Communications},
  volume={6},
  pages={6951},
  year={2015}
}

@article{neher2016new,
  title={A new figure of merit for organic solar cells with transport-limited photocurrents},
  author={Neher, Dieter and Kniepert, Juliane and Elimelech, Arik and Koster, L Jan Anton},
  journal={Scientific Reports},
  volume={6},
  number={1},
  pages={24861},
  year={2016},
  publisher={Nature Publishing Group UK London}
}

@article{saladina2023power,
  title={Power-law density of states in organic solar cells revealed by the open-circuit voltage dependence of the ideality factor},
  author = {Saladina,  Maria and W\"{o}pke,  Christopher and G\"{o}hler,  Clemens and Ramirez,  Ivan and Gerdes,  Olga and Liu,  Chao and Li,  Ning and Heum\"{u}ller,  Thomas and Brabec,  Christoph J. and Walzer,  Karsten and Pfeiffer,  Martin and Deibel,  Carsten},
  journal={Physical Review Letters},
  volume={130},
  number={23},
  pages={236403},
  year={2023},
  publisher={APS}
}

@article{wei1994photoresponse,
  title={Photoresponse of poly(\textit{para}-phenylenevinylene) light-emitting diodes},
  author={Wei, X. and Raikh, M. and Vardeny, Z. V. and Yang, Y. and Moses, D.},
  journal={Physical Review B},
  volume={49},
  number={24},
  pages={17480--17483},
  year={1994},
  doi={10.1103/PhysRevB.49.17480}
}

@article{wei1997photoresponse,
  title={Photoresponse and electroresponse studies of polymer light-emitting diodes},
  author={Wei, X. and Jeglinski, S. A. and Vardeny, Z. V.},
  journal={Synthetic Metals},
  volume={85},
  number={1--3},
  pages={1215--1218},
  year={1997},
  doi={10.1016/S0379-6779(97)80212-3}
}

@article{malliaras1998photovoltaic,
  title={Photovoltaic measurement of the built-in potential in organic light emitting diodes and photodiodes},
  author={Malliaras, G. G. and Salem, J. R. and Brock, P. J. and Scott, J. C.},
  journal={Journal of Applied Physics},
  volume={84},
  number={3},
  pages={1583--1587},
  year={1998},
  doi={10.1063/1.368227}
}

@article{mihailetchi2004photocurrent,
  title={Photocurrent Generation in Polymer-Fullerene Bulk Heterojunctions},
  author={Mihailetchi, V. D. and Koster, L. J. A. and Hummelen, J. C. and Blom, P. W. M.},
  journal={Physical Review Letters},
  volume={93},
  number={21},
  pages={216601},
  year={2004},
  doi={10.1103/PhysRevLett.93.216601}
}

@article{braun1984electric,
  title={Electric field assisted dissociation of charge transfer states as a mechanism of photocarrier production},
  author={Braun, Charles L.},
  journal={The Journal of Chemical Physics},
  volume={80},
  number={9},
  pages={4157--4161},
  year={1984},
  doi={10.1063/1.447243}
}

@article{perdigontoro2020barrierless,
  title={Barrierless Free Charge Generation in the High-Performance {PM6:Y6} Bulk Heterojunction Non-Fullerene Solar Cell},
  author={Perdig{\'o}n-Toro, Lorena and Zhang, Huotian and Markina, Anastasia and Yuan, Jun and Hosseini, Seyed Mehrdad and Wolff, Christian M. and Zuo, Guangzheng and Stolterfoht, Martin and Zou, Yingping and Gao, Feng and Andrienko, Denis and Shoaee, Safa and Neher, Dieter},
  journal={Advanced Materials},
  volume={32},
  number={9},
  pages={1906763},
  year={2020},
  doi={10.1002/adma.201906763}
}

@misc{armin2026what,
  title={What Photocurrent Versus Effective Voltage Tells Us About Charge Generation in Organic Solar Cells},
  author={Armin, Ardalan and Kay, Austin M. and Riley, Drew B. and Sandberg, Oskar J. and Meredith, Paul},
  year={2026},
  note={submitted 4 September 2026; v2 of 20 November 2026},
  eprint={2609.05170},
  archivePrefix={arXiv},
  doi={10.48550/arXiv.2609.05170},
  url={https://arxiv.org/abs/2609.05170}
}

@misc{deibel2025samsec,
  title={The (transport) resistance strikes back :
the photoshunt and other consequences},
  author={Deibel, Carsten and Saladina, Maria},
  year={2025},
  howpublished={Conference talk at Sustainable Advanced Materials for Solar Energy Conversion (SAMSEC) Workshop, 17 July 2025}
}

@misc{deibel2026return,
  title={Return of the transport resistance: what {$J_\mathrm{photo}$} vs. {$V_\mathrm{eff}$} really tells you},
  author={Deibel, Carsten},
  year={2026},
  howpublished={Blog post, 3 September 2026},
  url={https://blog.disorderedmatter.eu/2026/09/03/return-of-the-transport-resistance-what-jphoto-vs-veff-really-tells-you/}
}

@article{alam2026impact,
  title={Impact of Donor and Acceptor Fluorination on Energy Landscape of Organic Bulk Heterojunction Solar Cells},
  author={Alam, Shahidul and Khan, Jafar I. and N{\'a}da{\v{z}}dy, Vojtech and Sokeng, Aurelien D. and Islam, Md Moidul and Ahner, Johannes and Friebe, Christian and Althobaiti, Wejdan and Liu, Wenlan and Saladina, Maria and Hager, Martin and Schubert, Ulrich S. and Andrienko, Denis and Deibel, Carsten and Laquai, Fr{\'e}d{\'e}ric and Hoppe, Harald},
  journal={Small},
  volume={22},
  number={56},
  pages={e00079},
  year={2026},
  doi={10.1002/smll.202600079}
}

@article{yao2026directed,
  title={Directed assembly of cathode interlayers enables efficient binary organic solar cells},
  author={Yao, Jia and Zhang, Rui and Zhang, Ming and Wang, Tonghui and Jain, Nakul and Liu, Yushan and Liu, Caihe and Liu, Xiaohan and Zhang, Zhen and Meng, Shixin and Song, Aonan and Wang, Qingyuan and Chen, Qi and Gao, Feng and Zhang, Zhi-Guo and Li, Yongfang},
  journal={Nature Energy},
  year={2026},
  doi={10.1038/s41560-026-02148-w}
}

@article{kyaw2013improved,
  author  = {Kyaw, Aung Ko Ko and Wang, Dong Hwan and Wynands, David and Zhang, Jie and Nguyen, Thuc-Quyen and Bazan, Guillermo C. and Heeger, Alan J.},
  title   = {Improved light harvesting and improved efficiency by insertion of an optical spacer ({ZnO}) in solution-processed small-molecule solar cells},
  journal = {Nano Lett.},
  volume  = {13},
  number  = {8},
  pages   = {3796--3801},
  year    = {2013},
  doi     = {10.1021/nl401758g}
}

@article{li2026recycling,
  author  = {Li, Qian and Kong, Lingchen and Mei, Le and Ouyang, Shanchao and Ji, Yiwen and Fan, Baobing and Gao, Huanhuan and Gao, Wei and Qi, Feng and Guan, Zhiqiang and Zhang, Nan and Yip, Hin-Lap and Lee, Chun-Sing and Lei, Dangyuan and Zhang, Chunfeng and Tsang, Sai-Wing and Chen, Xian-Kai and Lin, Francis R. and Jen, Alex K.-Y.},
  title   = {Recycling of spin-triplet excitons in organic photovoltaics},
  journal = {Nature},
  volume  = {652},
  number  = {8112},
  pages   = {1204--1210},
  year    = {2026},
  doi     = {10.1038/s41586-026-10419-5}
}

@article{li2025organic,
  author  = {Li, Congqi and Cai, Yunhao and Hu, Pengfei and Liu, Tao and Zhu, Lei and Zeng, Rui and Han, Fei and Zhang, Ming and Zhang, Meng and Lv, Jikai and Ma, Yuanxin and Han, Dexia and Zhang, Meng and Lin, Qijie and Xu, Jingwen and Yu, Na and Qiao, Jiawei and Wang, Jiarui and Zhang, Xin and Xia, Jianlong and Tang, Zheng and Ye, Long and Li, Xiaoyi and Xu, Zihao and Hao, Xiaotao and Peng, Qian and Liu, Feng and Guo, Lin and Huang, Hui},
  title   = {Organic solar cells with 21\% efficiency enabled by a hybrid interfacial layer with dual-component synergy},
  journal = {Nat. Mater.},
  volume  = {24},
  number  = {10},
  pages   = {1626--1634},
  year    = {2025},
  doi     = {10.1038/s41563-025-02305-8}
}

@article{liraz2022charge,
  author  = {Liraz, Dan and Tessler, Nir},
  title   = {Charge dissociation in organic solar cells---from {O}nsager and {F}renkel to modern models},
  journal = {Chem. Phys. Rev.},
  volume  = {3},
  number  = {3},
  pages   = {031305},
  year    = {2022},
  doi     = {10.1063/5.0099986}
}

@article{saladina2020chargephotogeneration,
  title = {Charge Photogeneration in Non‐Fullerene Organic Solar Cells: Influence of Excess Energy and Electrostatic Interactions},
  volume = {31},
  DOI = {10.1002/adfm.202007479},
  journal = {Advanced Functional Materials},
  author = {Saladina,  Maria and Simón Marqués,  Pablo and Markina,  Anastasia and Karuthedath,  Safakath and W\"{o}pke,  Christopher and G\"{o}hler,  Clemens and Chen,  Yue and Allain,  Magali and Blanchard,  Philippe and Cabanetos,  Clément and Andrienko,  Denis and Laquai,  Frédéric and Gorenflot,  Julien and Deibel,  Carsten},
  year = {2020}
}

@article{limpinsel2010photocurrent,
  title = {Photocurrent in bulk heterojunction solar cells},
  volume = {81},
  DOI = {10.1103/physrevb.81.085203},
  journal = {Physical Review B},
  publisher = {American Physical Society (APS)},
  author = {Limpinsel,  M. and Wagenpfahl,  A. and Mingebach,  M. and Deibel,  C. and Dyakonov,  V.},
  year = {2010}
}

\end{document}